\documentclass[12pt,showkeys,pra,superscriptaddress,floatfix,nofootinbib,longbibliography]{revtex4-2}

\usepackage{graphicx}
\usepackage{color}
\usepackage{amsfonts}
\usepackage{eurosym}
\usepackage{xspace}
\usepackage{ulem}
\renewcommand{\d}{{\rm d}}

\newcommand {\E}  {\varepsilon}
\newcommand {\om} {\omega}

\newcommand {\calE} {{\cal E}}

\begin{document}

%%%%%%%
\title{Crystal-based light sources driven by LWFA electron beams:
the impact of beam energy spread}

\author{Illia Zymak}
\email[]{Illia.Zymak@eli-laser.eu}
\affiliation{ELI Beamlines, The Extreme Light Infrastructure ERIC,
Dolní B\v{r}e\v{z}any, Czech Republic}

\author{Michal Nevrkla}
%\email[]{michal.nevrkla@eli-laser.eu}
\affiliation{ELI Beamlines, The Extreme Light Infrastructure ERIC,
Dolní B\v{r}e\v{z}any, Czech Republic}

\author{Leonardo V. N. Goncalves}
% \email[]{leonardo.vilanova@eli-laser.eu}
 \affiliation{ELI Beamlines, The Extreme Light Infrastructure ERIC,
 Dolní B\v{r}e\v{z}any, Czech Republic}

 \author{Ji\v{r}i \v{S}i\v{s}ma}
%\email[]{Jiri.Sisma@eli-laser.eu}
\affiliation{ELI Beamlines, The Extreme Light Infrastructure ERIC,
Dolní B\v{r}e\v{z}any, Czech Republic}

\author{Filip Vitha}
%\email[]{Filip.Vitha@eli-laser.eu}
\affiliation{ELI Beamlines, The Extreme Light Infrastructure ERIC,
Dolní B\v{r}e\v{z}any, Czech Republic}

% %%%%%%%
% \author{Nigel J. Mason}
% %\orcid{0000-0002-4468-8324}
% \email{n.j.mason@kent.ac.uk}
% \affiliation{Physics and Astronomy,
% School of Engineering, Mathematics and Physics, University of Kent,
% Park Wood Rd, Canterbury CT2 7NH, UK}
%
\author{Andrei V. Korol}
% \orcid{0000-0002-6807-5194}
\email[]{korol@mbnresearch.com}
\affiliation{MBN Research Center, Altenh\"{o}ferallee 3, 60438 Frankfurt
am Main, Germany}

\author{Andrey V. Solov'yov}
% \orcid{ 0000-0003-1602-6144}
\email[]{solovyov@mbnresearch.com}
\affiliation{MBN Research Center, Altenh\"{o}ferallee 3, 60438 Frankfurt
am Main, Germany}

%%%%%%%%%%%%%%%%
\begin{abstract}

We demonstrate that the energy spread of electron beams produced at the
ELI-ELBA facility using the laser wakefield acceleration (LWFA)
technique does not significantly alter the spectral distribution of the
channelling radiation compared to that emitted by monoenergetic beams.
The results of numerical simulations are presented
to  characterise the radiation emitted by electron beams with
an average energy within the 1-5 GeV range, incident on a 600-micron-thick
single silicon crystal along the (110) plane.
The analysis is performed for the beams with a Gaussian energy distribution
and for the distributions measured at ELI.
We demonstrate that, for the LWFA beams with an average current of 1 nA,
a photon flux of several units of $10^5$ ph/s up to several units
of $10^6$ ph/s within a 1 per cent bandwidth and
in the photon energy range of several tens of MeV
can be achieved by varying the half-angle of the emission cone from
125 to 750 $\mu$rad.
\end{abstract}

% \pacs{61.85.+p, 41.60.-m, 41.75.Ht, 02.70.Uu, 07.85.Fv}

%61.85.+p  Channeling phenomena
%41.60.-m  Radiation by moving charges} \and
%41.75.Ht  Relativistic electron and positron beams} \and
%02.70.Uu  Applications of Monte Carlo methods}}
%07.85.Fv X- and γ-ray sources, mirrors, gratings, and detect
\maketitle

 %%%%%%%%%%%%%%%%%%%%%%%%%%%%%%%%%%%%%%%%%%%%%%%%%%%%%%%%%%%%%%%%%
\section{Introduction  \label{Introduction}}

Laser wakefield acceleration (LWFA) enables compact generation of
high-energy electron beams \cite{ELI-Ref01,ELI-Ref02,ELI-Ref03}.
Nowadays, the LWFA technique has reached a point where it can be used
as a reliable solution for steady ultrarelativistic electron beam delivery technology.
This allows for a broad range of applications  \cite{ELI-Ref14}.
LWFA exploits the extremely intense electric fields generated
by ultra-powerful, ultra-short laser pulses focused on gas targets to
create highly nonlinear plasma for generating relativistic electron beams.
This method produces electron beams at the scales that are much smaller
than are exploited in modern particle accelerators.

The LWFA-based ELBA laboratory at the ELI Beamlines
facility in Czech Republic is capable of delivering ultra-short
(fs range) high-energy electron beams within the
GeV energy range \cite{ELI-Ref05,ELI-Ref10}.

A beam of ultra-relativistic electrons (and / or positrons) is one
of the key elements of novel intense Crystal-based gamma-ray Light
Sources (CLS), which can  operate in the
photon energy range from hundreds of keV to the GeV domain
\cite{KorolSolovyov:EPJD_CLS_2020,CLS-book_2022}.
The case studies presented in Ref.
\cite{KorolSushkoSolovyov:PRAB_v27_p100703_2024}
for electron beams incident on thick oriented crystals
have demonstrated that CLS can compete with the most advanced
laser-Compton light source HIGS \cite{NextGenerationGammaRayLS2022}.
In particular, it was shown that for a 10 $\mu$A electron beam,
the average photon flux in the energy range of $1-100$ MeV
emitted within the $10-1000$ $\mu$rad cone and 1 per cent
bandwidth can be as high as $10^{10}$ ph/s.
This value is higher than the number of photons “on the target” at the
HIGS facility.

The practical realisation of CLSs is the primary objective of
the current  Horizon  Europe EIC-Pathfinder-2021
project TECHNO-CLS \cite{TECHNO-CLS}.
The operational principle of CLS relies on the phenomenon known
as channelling motion.
This type of motion is experienced by ultra-relativistic charged
particles that are incident on an oriented crystal at small angles to
the crystal plane (or axis).
These particles move further along the crystallographic direction due
to the collective action of the electrostatic fields of the lattice atoms
\cite{Lindhard}.
CLSs can be realised by using crystals of different geometries.
A channelling particle emits intense channeling radiation (ChR)
\cite{ChRad:Kumakhov1976}, which forms the basis of a CLS based on single
crystals \cite{KorolSushkoSolovyov:PRAB_v27_p100703_2024}.
Additionally, channeling motion in bent crystals invokes
synchrotron-type radiation \cite{Mazzolari-EtAl:PRL_112_135503_2014,
Shen-EtAl:NIMB_v424_p26_2018}.
Results of experimental measurements of the radiation emitted in bent
crystals can be found in Refs.
\cite{BandieraEtAl_PRL_v115_025504_2015,BandieraEtAl_EPJC_v81_284_2021,%
NegrelloEtAl_EPJC_v86_923_2026}.
In a periodically bent crystal, crystalline undulator radiation (CUR)
is emitted within a distinctly different range of photon energies to ChR
\cite{KSG_review2004,ChannelingBook2014}
The peak intensity of CUR can be tuned by changing the beam energy,
the bending amplitude and period, the type and thickness of the crystal,
and the detector aperture \cite{CLS-book_2022}.
The detection of CUR has recently been reported in the experiments with
855 MeV electron beam at MAinz MIcrotron (MAMI)
\cite{Backe-EtAl:PhysRevRes_v8_023200_2026}
and with 35 GeV positrons at CERN
\cite{BandieraEtAl_arXiv2611.15542_2026}.

Recently, the possibility of constructing a CLS using LWFA electron
beams has been demonstrated independently
in Refs. \cite{Sytov-LWFA} and \cite{ZymakEtAl:arXiv2610.25336_2026}.
Ref. \cite{Sytov-LWFA} also explored the generation of secondary
sources of positrons and neutrons from the same setup.
The case studies presented in Ref. \cite{ZymakEtAl:arXiv2610.25336_2026}
have characterised gamma-ray CLSs based on the exposure of single
silicon crystals to electron beams available at the ELI-ELBA.
This was achieved through rigorous numerical simulations of the
channeling process and numerical characterisation of the ChR
emitted by few-GeV electrons incident on single silicon crystals
along the (110) plane.
The simulations were performed using the currently attainable
divergencies of the beam, as well as smaller values believed
to be achievable in the near future.
It was demonstrated that, with an average beam current of 1 nA,
a photon flux of $10^6$ ph/s can be achieved in the photon energy
range from few MeV up to several tens of MeV is varying the
beam energy $\E$ from 1 to 4 GeV and using crystalline targets
with thicknesses of several hundred microns.

To improve the electron beam quality of the ELBA beamline, several techniques have
been successfully implemented to reduce the divergence,
see Refs. \cite{ELI-Ref14,ELI-Ref15}.
The Active Plasma Lens (APL) technology (see Ref. 18) has now reached
the prototyping stage and is ready for deployment at the facility.
This technology enables the rms beam size to be reduced to 100 $\mu$rad,
corresponding to a beam divergence of $\sigma_{\theta}= 50$ $\mu$rad.
For $\E=1-5$ GeV electrons, this value of divergence is smaller than
Lindhard's critical angle $\theta_L=\sqrt{2U_0/\E}$,
where $U_0$ is the depth of the interplanar potential \cite{Lindhard}.
For the (110) and (111) planar channels in silicon and diamond crystals
$U_0\approx 20$ eV
(see, for example, \cite{KorolSushkoSolovyov:EPJD_v75_p107_2021,%
ScandaleTaratin:PhysRep_v815_p1_2019}),
resulting in values $\theta_L\approx 200$ and 90 $\mu$rad for
$\E=1$ and 5 GeV, respectively.
Therefore, from this viewpoint, the channeling experiments can be
effectively carried out at the ELBA beamline.

The intensity of ChR is maximal at a certain photon energy,
$\hbar\om_{\max}$, which increases with $\E$.
In the vicinity of the maximum, the intensity of ChR in a crystalline medium
greatly exceeds that of the incoherent bremsstrahlung emitted by a projectile
of the same energy in an amorphous medium of the same thickness.
The case studies presented in Refs.
\cite{Sytov-LWFA,ZymakEtAl:arXiv2610.25336_2026}
referred to monoenergetic beams.
However, the energy spread of the LWFA beams is much larger than that of
conventional accelerator beams.
For example, the relative energy spread of electron beams at
the MAMI \cite{Jankowiak-EPJA_v28_p149_2006},
DESY \cite{Diener-EtAl:PR-AB_v22_101301_2019}, and
SLAC \cite{Yakimenko-EtAl:PR-AB_v22_101301_2019}
facilities is $10^{-4}$, $10^{-3}$ and $10^{-2}$, respectively.
These values are much smaller than the 0.1–0.5 range, which characterises
the ELI ELBA beams \cite{ELI-Ref14}.
It is therefore important to consider the extent to which the spectral profile
of ChR is affected by the beam energy spread.

In this paper we present the results of a detailed analysis of this issue.
The analysis has been performed for different forms of
the energy distribution function of the beam particles, including,
in particular, the distributions characterised experimentally
at the ELI ELBA beamline facility \cite{ELI-Ref14}.

%%%%%%%%%%%%%%%%%%%%%%%%%%%%%%%%%%%%%%%%%%%%%%%%%%%%
\section{Results and discussion \label{Results}}

To simulate the propagation of ultra-relativistic electrons
in a crystalline medium we used the
commercially available scientific software package
\textsc{MBN Explorer} \cite{MBNExplorer_2012}, which utilises
the relativistic classical molecular dynamics (Rel-MD)
framework \cite{MBN_ChannelingPaper_2013}.
An overview of the relevant algorithms, which are implemented in the
software package is given in
\cite{KorolSushkoSolovyov:EPJD_v75_p107_2021,CLS-book_2022,%
KorolSolovyov:EPJD_v80_25_2026}.

The simulations were performed for electron beams incident
on a silicon single crystal oriented along the (110) plane.
The thickness of the crystals ($L$) along the centreline of
the incident beam was fixed at 600 $\mu$m.
The beam energy was varied from $\E=1$ to 5 GeV in steps
of 0.2 GeV.
The angular spread (divergence) of the beam particles was described
by a Gaussian
distribution with a variance of $\sigma_{\theta}=50$ $\mu$rad.
This corresponds to a round beam spot with an RMS angular size of
100 $\mu$rad.

For each monoenergetic beam of energy $\E$, a statistically significant number
 of trajectories (approximately 5000) were simulated.
The spectral distribution $\d E(\om; \E)/\d(\hbar \om)$ of the radiation
emitted by all beam particles was calculated by averaging the distributions
for individual trajectories.
The photon energy range of 0.2–200 MeV was considered.
The half-angle $\theta_0$ of the emission cone (along the incident beam),
within which the radiation was collected, was varied from 0 to 750
$\mu$rad.
The latter value, measured in units of the natural emission cone
$1/\gamma$, is approximately equal to 7.5 for a 5 GeV projectile
and 1.5 for a 1 GeV one.

These spectral distributions $\d E(\om; \E)/\d(\hbar \om)$ were
then used to calculate the spectra and the number of
photons per unit time and within a bandwidth ($\Delta \om /\om$)
emitted by a polyenergetic beam with an energy spread:
\begin{eqnarray}
\left\langle {\d E(\om) \over \d(\hbar \om)}\right\rangle
=
\int_{\E_{\min}}^{\E_{\max}} f(\E)
{\d E(\om; \E) \over \d(\hbar \om)} \d \E\, ,
\label{Results:eq.01} \\
N_{\rm ph}
=
6.24\times 10^{9}
\left\langle {\d E(\om) \over \d(\hbar\om)}\right\rangle
{\Delta \om \over \om} I \mbox{[nA]}\, .
\label{Results:eq.01a}
\end{eqnarray}
In the first formula, $f(\E)$ stands for the energy distribution function of the
beam particles.
In Eq. (\ref{Results:eq.01a}), the numerical factor stands for the ratio $I/e$ where
the beam current $I$ is measured in nano-amperes and the elementary charge is
$e=1.602\times 10^{-19}$ C.

To simplify referencing in the text, the following short-hand
notations will be used:
\begin{eqnarray}
{\d E(\om; \E) \over \d(\hbar \om)}
\equiv
\calE(\om; \E)\,,
\qquad
\left\langle {\d E(\om) \over \d(\hbar \om)}\right\rangle
\equiv
\langle\calE(\om)\rangle\, .
\label{Results:eq.01b}
\end{eqnarray}

\begin{figure} [h]
\centering
\includegraphics[clip,width=0.491\textwidth]{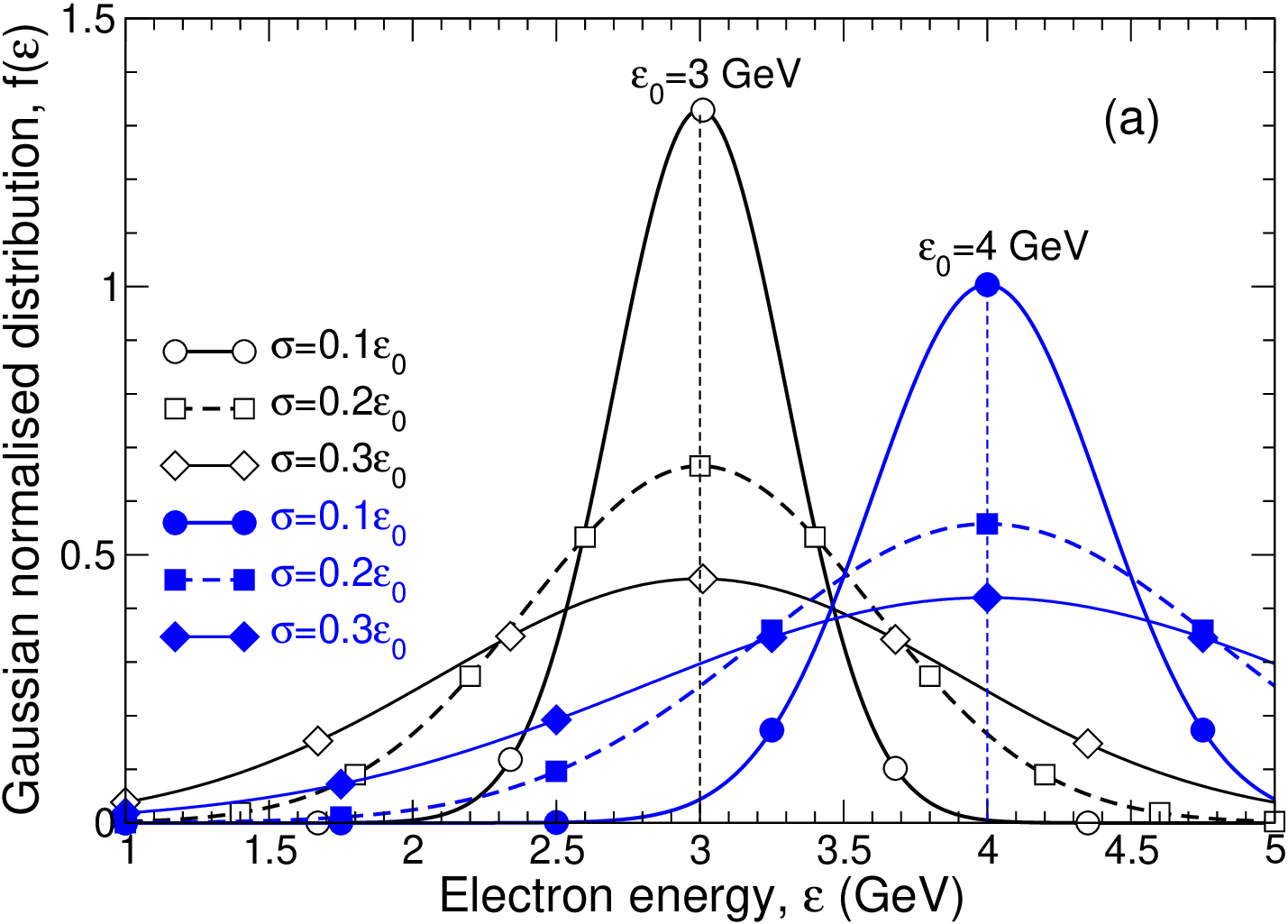}%{GaussianDistribution_v04.eps}
\hspace*{0.05cm}
\includegraphics[clip,width=0.491\textwidth]{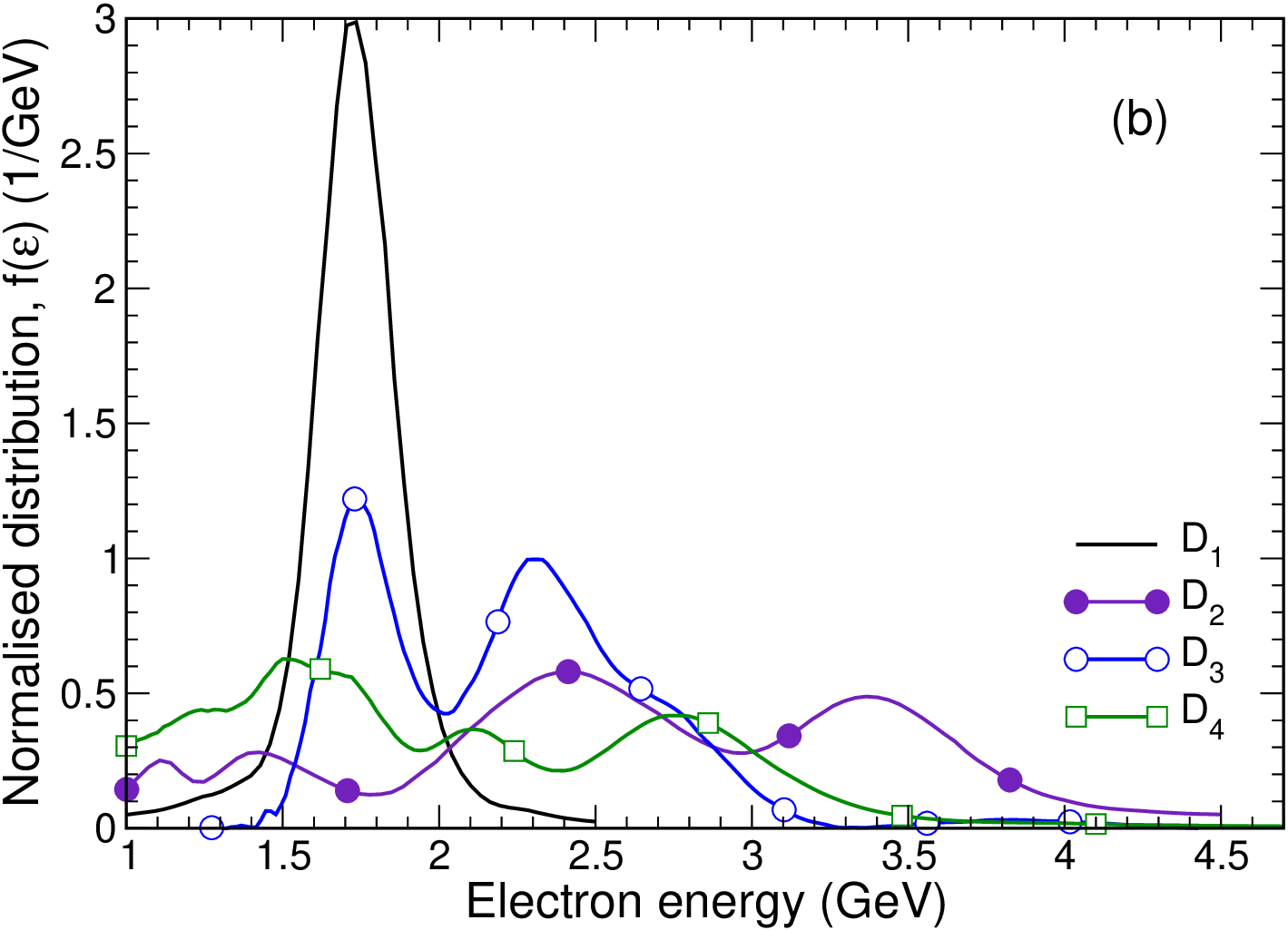}%{ELI-Distributions_v03.eps}
\caption{
\textbf{(a)} The Gaussian distributions for $\E_0=3$ and 4 GeV
(black and blue curves, respectively),
normalised within the interval from 1 to 5 GeV.
For each value of $\E_0$, the distributions are shown for three
variances, as indicated in the legend.
\textbf{(b)} Distributions D$_i$ ($i=1,\dots,4$)
characterised experimentally at
the ELI Beamlines facility \cite{ELI-Ref14}. }
\label{BeamDistributions.fig}
\end{figure}

The case studies presented below in the paper refer to
(i) Gaussian distributions, and
(ii) distributions measured experimentally at the ELI Beamlines
facility \cite{ELI-Ref14}.
The Gaussian distributions considered
\begin{eqnarray}
f(\E)
=
C\exp\left(-{(\E-\E_0)^2 \over 2\sigma^2}\right)\,,
\label{Results:eq.02}
\end{eqnarray}
were centred at $\E_0=3$ and 4 GeV with variances
$\sigma = (0.1, 0.2, 0.3)\E_0$.
In each case, the constant $C$ was calculated by normalising
the distribution within the interval from $\E_{\min}=1$ GeV to
$\E_{\max}=5$ GeV.
These distributions are shown in
Fig. \ref{BeamDistributions.fig}(a).

Figure \ref{BeamDistributions.fig}(b) presents the
experimentally measured distributions,
labelled D$_i$, $i=1,\dots,4$,
as indicated in the legend.

%%%%%% Gaussian distribution
% %%%%%%%%%%%%%%%%%%%%%%%%%%%%%%%%%%%%

%%%%%%%%%%%%%%%%%%%%%%%%%%%%%%%%%%%%%%%%%%%%%%%%%%%%%%%%%%%%%%%%%
\subsection{Spectra for monoenergetic beams  \label{Monoenergetic}}

\begin{figure} [h]
\centering
\includegraphics[clip,width=0.491\textwidth]{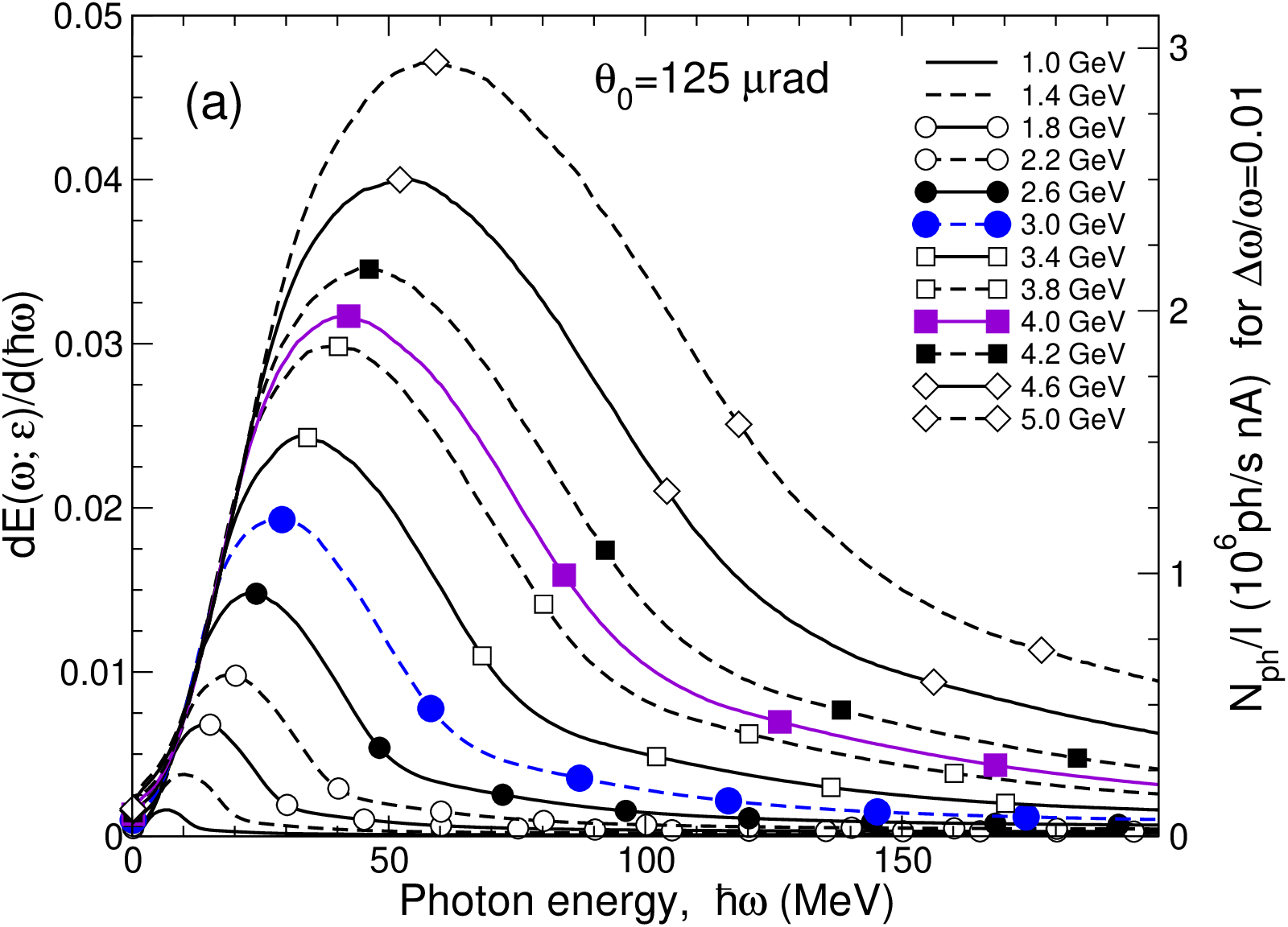}%{Monochromatic_125urad_v02.eps}
\hspace*{0.05cm}
\includegraphics[clip,width=0.491\textwidth]{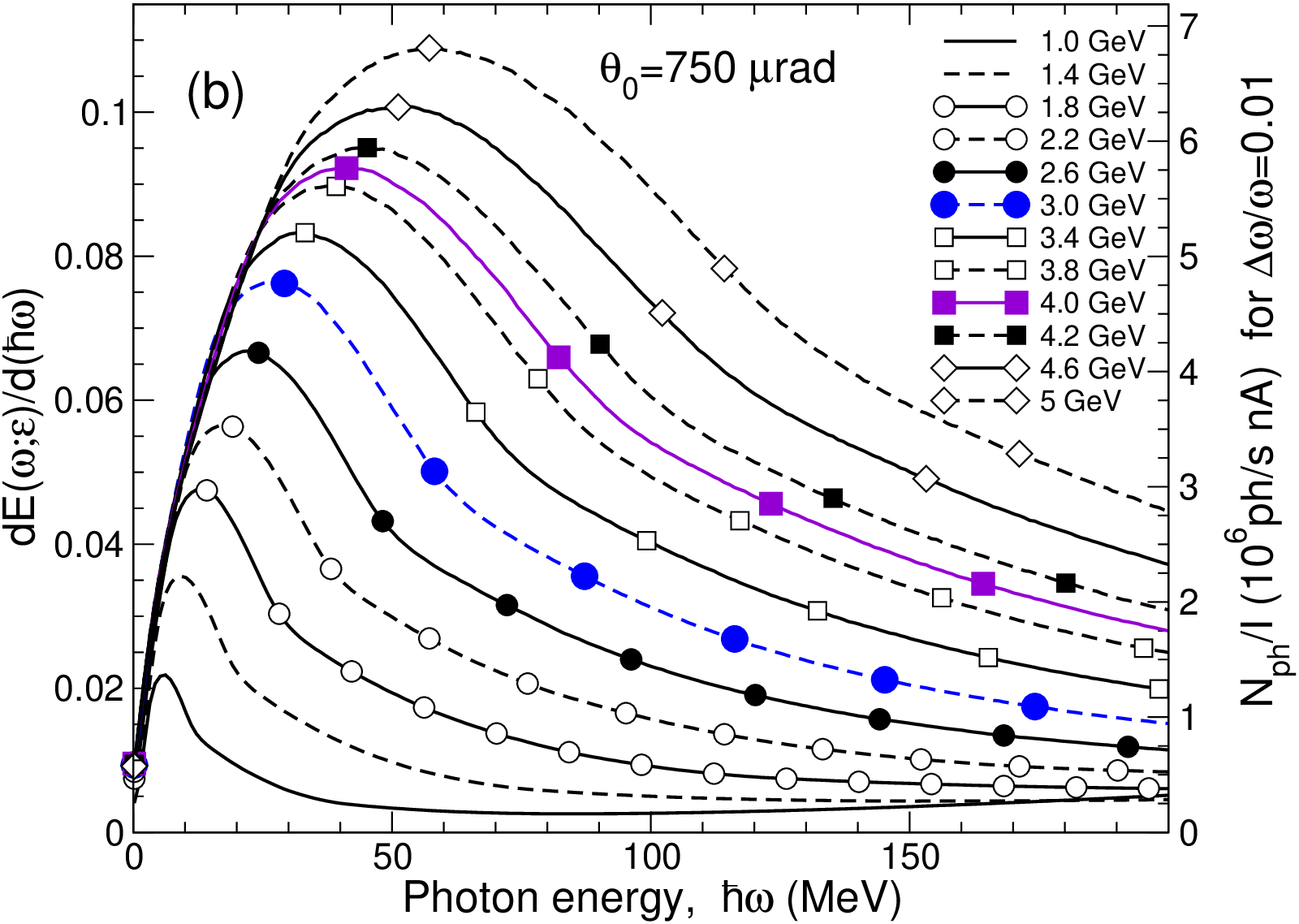}%{Monochromatic_750urad_v02.eps}
\caption{
The spectral distribution of radiation (left axes)
and the number of photons per second and per 1 nA of the beam current
(right axes) emitted by monoenergetic electron beams with
$\E$ from 1 to 5 GeV within the cones with half-angles of
$\theta_0 = 125$ $\mu$rad
and 750 $\mu$rad, graphs (a) and (b), respectively.
The number of photons is calculated for the bandwidth
$\Delta \om /\om = 0.01$.
}
\label{dE-Monochromatic.fig}
\end{figure}

Figure \ref{dE-Monochromatic.fig} shows
the spectral distributions $\d E(\om; \E)/\d(\hbar \om)$
of the channeling radiation
(left vertical axes) and the corresponding number of emitted photons per 1 nA
of the beam current and per a 1 \% bandwidth (right vertical axes),
calculated for the monoenergetic electron beams with energies ranging
from 1 to 5 GeV.
The graphs (a) and (b) correspond to the radiation collected
within the cones (along the direction of the incident beam)
with half-apertures of $\theta_0 = 125$
and 750 $\mu$rad, respectively.

%%%%%% Spectra for monoenergetic beams
% %%%%%%%%%%%%%%%%%%%%%%%%%%%%%%%%%%%%

When comparing the spectra corresponding to different
beam energies $\E$,
two features should be noted.
The first concerns the dependence of the photon energy $\hbar\om_{\max}$,
corresponding to the maximum of the distribution, on $\E$.
The data presented allows one to derive a scaling law
$\hbar\om_{\max}\propto \E^{a}$ with $a\approx 1.35-1.4$.
Due to the anharmonicity of electron channeling oscillations,
this value differs the typical value of
$a\approx 1.5$ for the positron channeling (see,
for example, \cite{BakEtAl_NuclPhysB_v254_p491_1985}).

The second feature concerns the evolution of the maximum
value of the distribution,
$\calE_{\max}(\om; \E)\equiv \calE_{\max}$,
with variation in $\E$ and $\theta_0$.
To discuss this feature and to provide qualitative explanation
let us compare the spectra for the highest, $\E=5$ GeV, and
the lowest, $\E=1$ GeV, beam energies.

The ratio of $\calE_{\max}$ at $\E=5$ GeV to that at 1 GeV decreases
from approximately 30 for the smaller aperture to ca 5 at the larger
aperture.
To explain this decrease, consider the following arguments.

Firstly, the cone of $125$ $\mu$rad, measured in units of the natural
emission cone $1/\gamma$,  is 1/4 and 5/4 for 1 and 5 GeV projectiles,
respectively.
Hence, much smaller fraction of the photons is emitted within this cone by
an electron with the smaller energy than with the larger energy.
As $\theta_0$ increases, the relative fraction of photons emitted
by a 1 GeV projectile increases more.

Secondly, channeling radiation is emitted by beam particles from the channeling segments of their trajectories.
Particles moving in the channeling mode experience multiple
scattering along the crystallographic plane perpendicular
to the direction of the incident beam.
The rms planar angle, $\theta_{\rm rms}$, of multiple scattering
for a particle of energy $\E$ (measured in MeV)
at a distance $z$ in a medium
can be \textit{estimated} using the following formula derived for
the amorphous medium
\cite{ParticleDataGroup2026}:
\begin{eqnarray}
\theta_{\rm rms}
=
{13.6 \over \E }
\sqrt{z \over L_{\rm rad} }\,.
\label{Monochromatic:eq.01}
\end{eqnarray}
Here $L_{\rm rad}$ is the radiation length, i.e. the average distance
a high-energy electron travels through a material before losing all
but 1/e of its energy due to radiation.
From Eq. (34.25) in Ref. \cite{ParticleDataGroup2026})
one calculates that $L_{\rm rad}=9.47$ cm for amorphous silicon.
For $z=600$ $\mu$m the estimate (\ref{Monochromatic:eq.01}) results in
$\theta_{\rm rms}\approx 1100$ and 220 $\mu$rad for $\E=1$ and 5 GeV
projectiles, respectively.
Therefore, for both energies $\theta_{\rm rms}\approx 2/\gamma$.
For the smaller value of $\theta_0$ a strong relation
$\theta_{\rm rms}\gg \theta_0$ is valid for the 1 GeV electrons,
whereas for the 5 GeV projectile it is
$\theta_{\rm rms} \gtrsim \theta_0$.
Consequently, lower-energy electrons emit a much smaller fraction of
photons within the cone $2\theta_0$ whose axis is aligned with the
direction of the incident beam.
With an increase in $\theta_0$, this fraction increases.

Finally, there is another factor that increases the value of
$\calE_{\max}$ with the projectile energy $\E$ and which is independent on
the emission angle $\theta_0$.
In a thick crystal the radiation intensity
is proportional to the total length, $L_{\rm ch}$, of all
channelling segments of the particle’s trajectory.
For the crystal thickness $L$ much larger than the dechannelling length,
this quantity, averaged over all particles in the beam,
increases due to a number of re-channelling events.
Calculation performed using the simulated trajectories
in a $L=600$ $\mu$m thick crystal have shown that
$L_{\rm ch}$ steadily increases from approximately 90 $\mu$m at
$\E=1$ GeV up to 160 $\mu$m for a 5 GeV electron.
This is an additional factor that contributes to the increase in radiation
intensity with beam energy, although it is not the principal factor.

%%%%%%%%%%%%%%%%%%%%%%%%%%%%%%%%%%%%%%%%%%%%%%%%%%%%%%%%%%%%%%%%%
% \pagebreak
\subsection{Spectra for Gaussian beams \label{Gaussian-beams}}

The monoenergetic spectra discussed in Sect. \ref{Monoenergetic}
were used to calculate spectral distributions averaged
over the energy interval from 1 to 5 GeV
using the Gaussian distributions,
Eq. (\ref{Results:eq.02}) and Fig. \ref{BeamDistributions.fig}(a).
The numerical integration was carried out using simple trapezoidal rule.
For each value of the photon energy, the number of integration
points was increased by constructing a cubic spline.

\begin{figure} [ht]
\centering
\includegraphics[clip,width=0.49\textwidth]{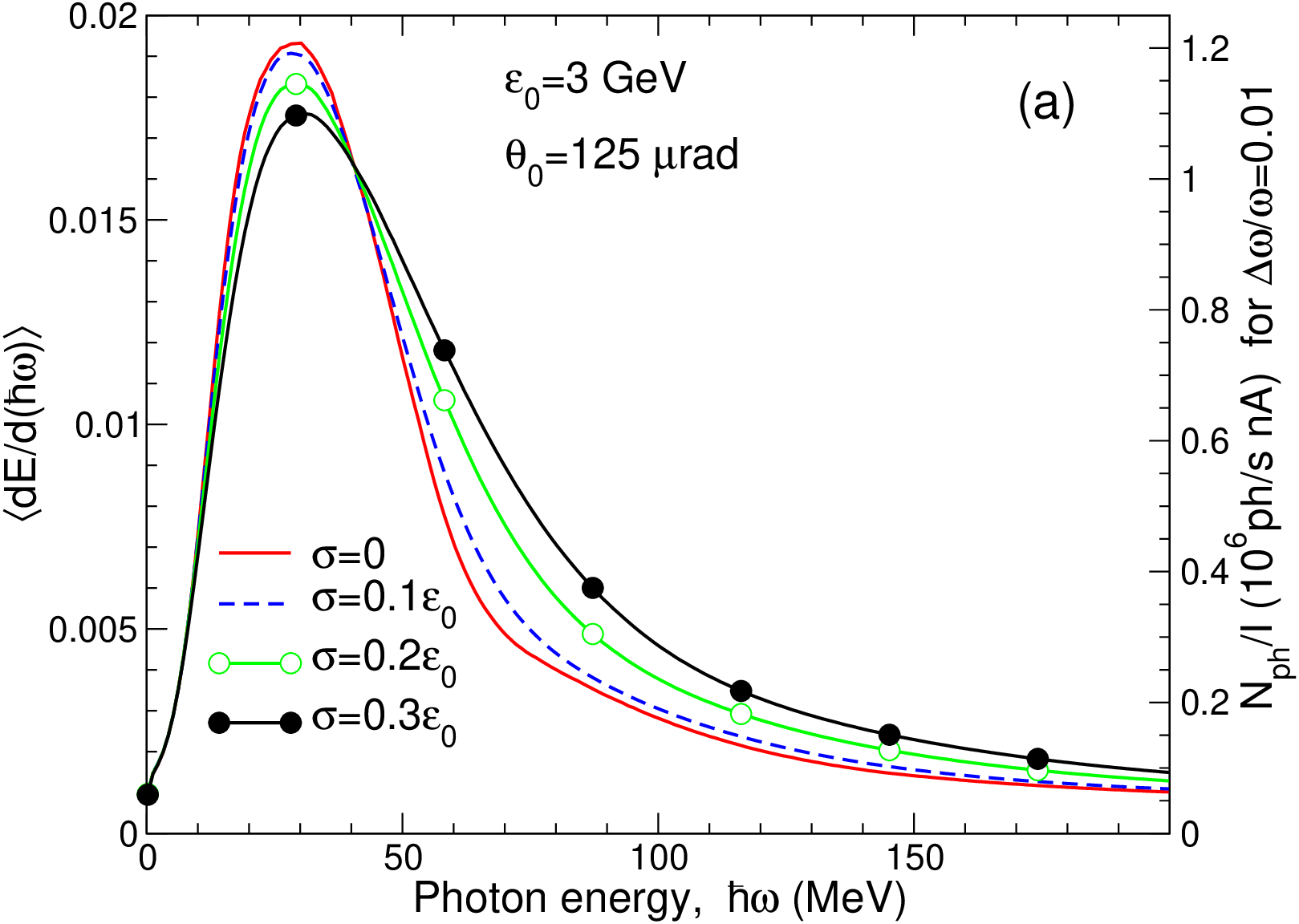}%{e-3_0GeV_125-dE_Gauss_v03.eps}
\hspace*{0.05cm}
\includegraphics[clip,width=0.49\textwidth]{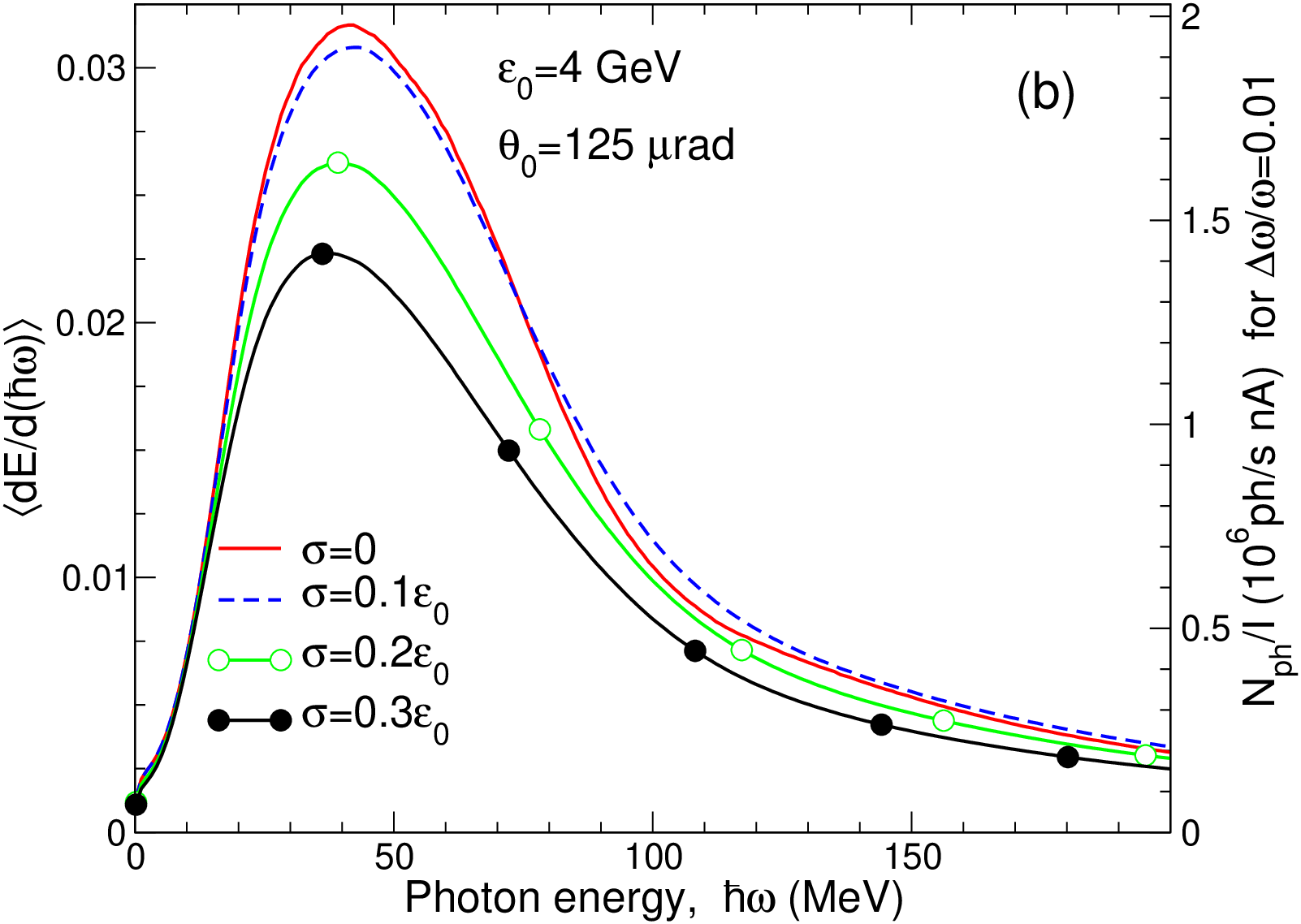}%{e-4_0GeV_125-dE_Gauss_v03.eps}
\\ \vspace*{0.4cm}
\includegraphics[clip,width=0.49\textwidth]{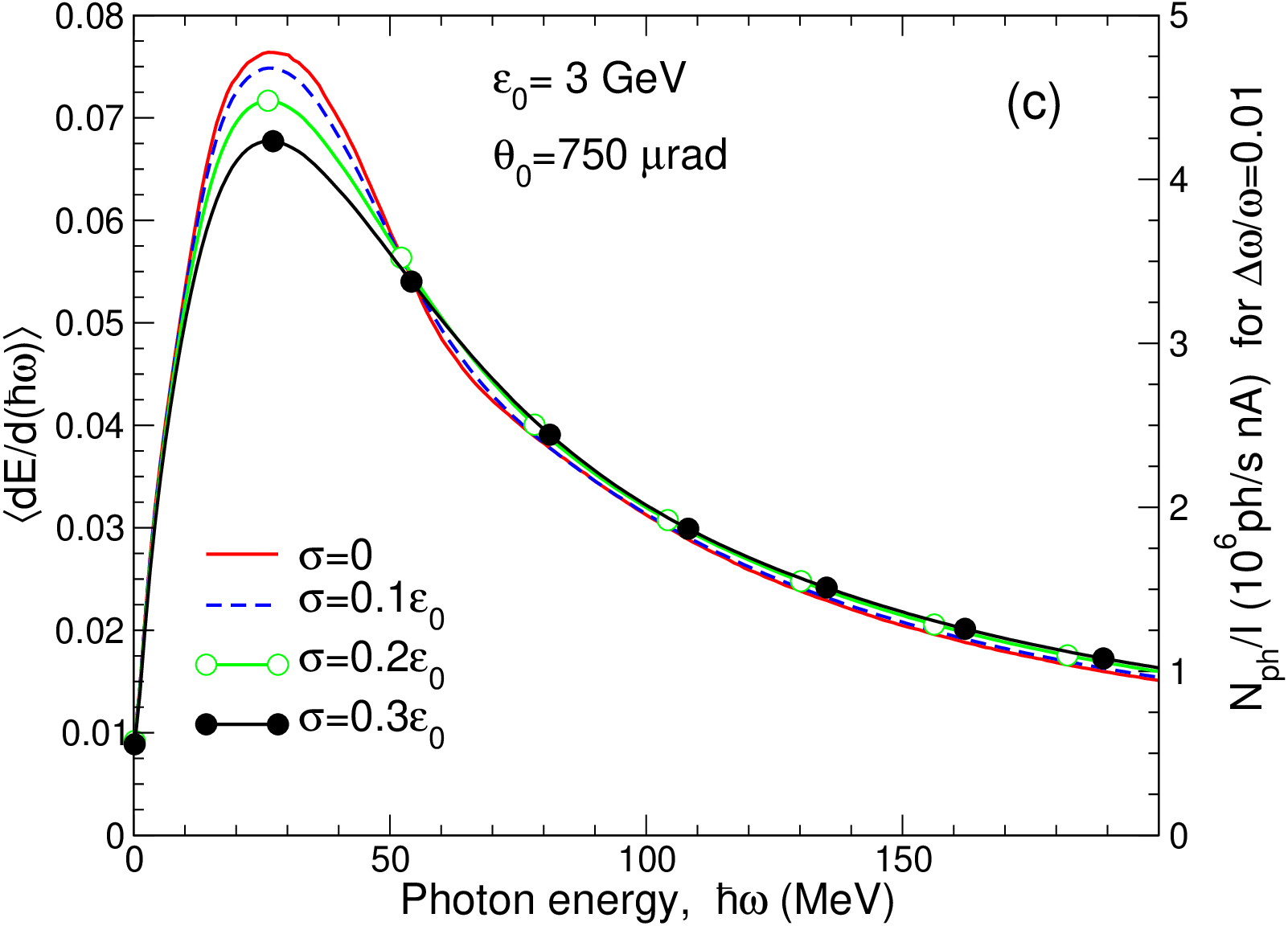}%{e-3_0GeV_750-dE_Gauss_v03.eps}
\hspace*{0.05cm}
\includegraphics[clip,width=0.49\textwidth]{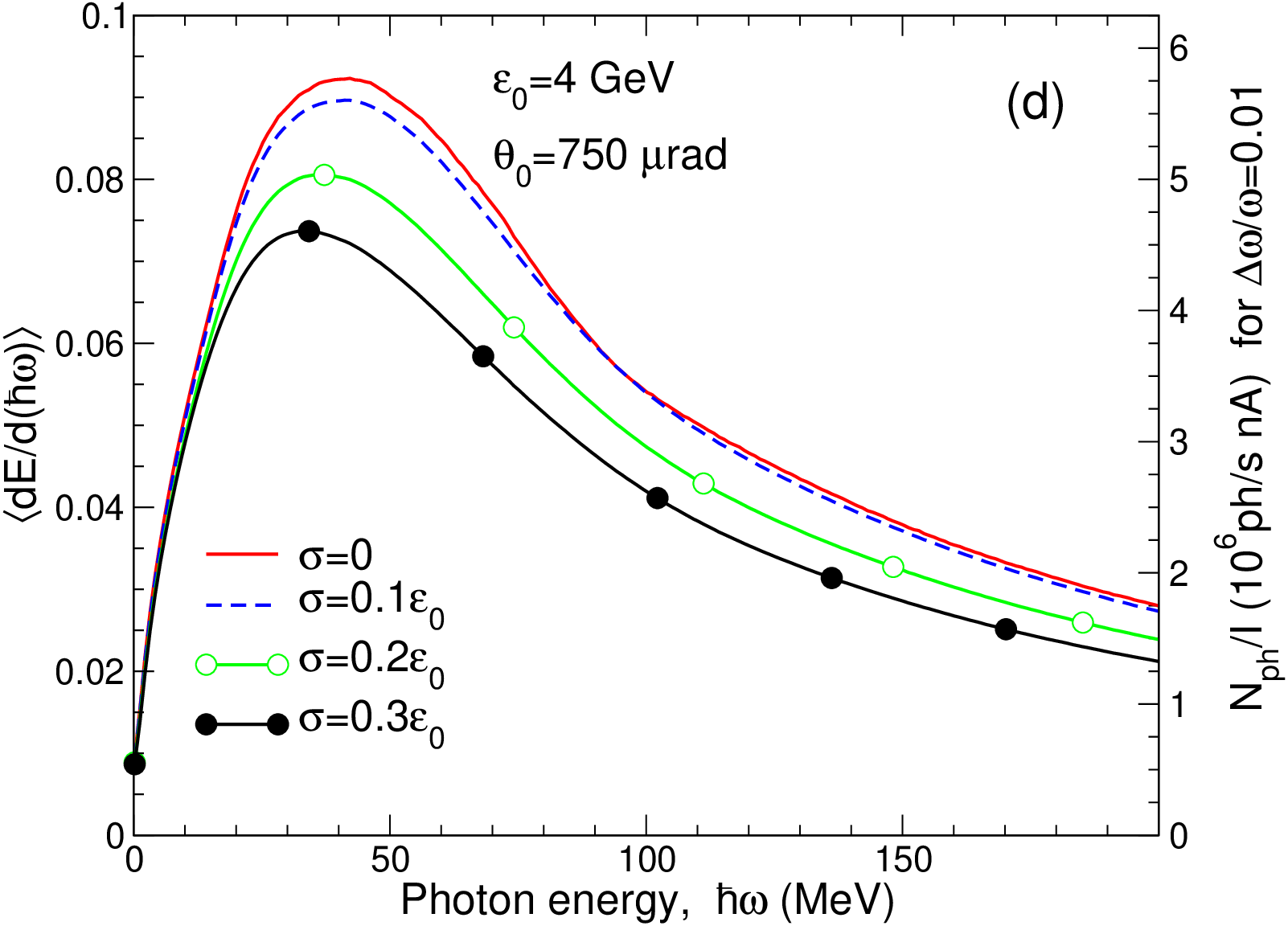}%{e-4_0GeV_750-dE_Gauss_v03.eps}
\caption{
The spectral distribution of radiation (left axes)
and the number of photons per second and per 1 nA of the beam current
(right axes) emitted by Gaussian beams with
$\E_0=3$ and 4 GeV (left and right columns, respectively)
within the cones with half-angles of
$\theta_0 = 125$ and 750 $\mu$rad shown in the top and
bottom rows, respectively.
In each graph, the different curves correspond to the variances in
distribution, $\sigma$, indicated in the legends as fractions of
$\E_0$.
The curves with $\sigma=0$ correspond to the monoenergetic beams
of energy $\E_0$.
The number of photons is calculated for the bandwidth
$\Delta \om /\om = 0.01$.
}
\label{dE-Gauss.fig}
\end{figure}

The averaged spectra are shown in Figs. \ref{dE-Gauss.fig}(a)-(d).
The left and right columns
correspond to $\E_0=3$ and 4 GeV, respectively.
The top and bottom rows show the results obtained for the emission angles
of $\theta_0=125$ and 750 $\mu$rad, respectively.
In each graph, the dependence for $\sigma=0$ (solid curves)
corresponds to the monoenergetic beam of energy $\E_0$, see
Fig. \ref{dE-Monochromatic.fig}.

%%%%%% Spectra for Gaussian beams
%%%%%%%%%%%%%%%%%%%%%%%%%%%%%%%%%%%%%

A comparison of the presented dependencies shows that,
in all cases (a)-(d), the maximum values
$\langle\calE(\om)\rangle_{\max}$
decrease monotonically with an
increase in the energy spread,  $\sigma$.
Relative to the maximum intensity of the monoenergetic beam
($\sigma=0$) the decrease is not dramatic.
For $\E_0=3$ GeV,  the decrease ranges from 2 to 10 per cent as
the variance varies from 0.1 to 0.3 units of $\E_0$.
For $\E_0=4$ GeV, the decrease is somewhat larger, varying from
approximately 5 to 25 per cent.

Beyond the position of the maximum, the changes in the spectral distributions
due to beam energy broadening become less unique.
For the lower energy $\E_0$ and smaller angle $\theta_0$ the order
becomes inverted, i.e. larger values of $\sigma$ lead to larger values of
$\langle\calE(\om)\rangle$, see Fig. \ref{dE-Gauss.fig}(a).
As the emission angle increases, all curves beyond $\hbar\om \approx 50$ MeV
become virtually indistinguishable, Fig. \ref{dE-Gauss.fig}(c).
For the higher energy of 4 GeV, the dependencies shown in
graphs (b) and (d) exhibit more regular behaviour.
In all cases, except for $\sigma=0.1\E_0$ in graph (b),
the values of $\langle\calE(\om)\rangle$ decrease as $\sigma$ increases.

These features can all be semi-quantitatively explained by
(i) accounting for the features of the  monoenergetic spectra
$\calE(\om; \E)$ discussed in Sect. \ref{Monoenergetic},
and
(ii) analysing the contributions of $\calE(\om; \E)$ to the
integral in Eq. (\ref{Results:eq.01}),
which is truncated at $\E_{\max}=5$ GeV.

Changes in the values of $\langle \calE(\om) \rangle$, compared to those
for the monoenergetic beams, are due to the balance of contributions
from the sub-intervals $\Delta_1 = \left[\E_{\min},\E_0\right]$
and $\Delta_2 = \left[\E_0, \E_{\max}\right]$
to the integral in Eq. (\ref{Results:eq.01}).
In $\Delta_1$, the values of spectral distributions $\calE(\om; \E)$
are lower than those for $\E=\E_0$.
Therefore, the integration over this interval decreases the spectrum.
The integration over $\Delta_2$ moves the result in the opposite
direction.

The energy of 3 GeV lies in centre of the entire integration interval.
The Gaussian function (\ref{Results:eq.02}) centred at $\E_0=3$ GeV
is symmetrically distributed in the sub-intervals $\Delta_1$ and $\Delta_2$.
Therefore, for a given photon energy, the balance between the
contributions of the two sub-intervals is due to the
rates at which the values of $\calE(\om; E)$ decrease in
$\Delta_1$ and increase in $\Delta_2$.
In the vicinity of the maximum, i.e. for $\hbar\om\approx20-40$ MeV,
the contribution of the $\Delta_2$ interval partly compensates for
the decrease in the spectrum due to the integration over $\Delta_1$.
This results in a moderate decrease in the peak intensity of the averaged
spectra seen in Figs. \ref{dE-Gauss.fig}(a) and (c).
In the photon energy range $\hbar\om \gtrsim 50$ MeV,
the radiation emitted by $\E < 3$ GeV beams within the cone
with a half-angle of 125 $\mu$rad is much less intense than that emitted by
the beams of higher energies, see Fig. \ref{dE-Monochromatic.fig}(a).
Consequently, the curves with $\sigma > 0$ lie higher than the
$\sigma = 0$ curve that characterises the monochromatic beam
(see Fig. \ref{dE-Gauss.fig}(a)).
For the larger value of $\theta_0$, when the intensity of radiation emitted
by the beams of lower energies increases, the averaged intensity
virtually does not depend on $\sigma$.
For larger values of $\theta_0$, when the intensity of radiation emitted
by lower-energy beams increases, the averaged intensity virtually
does not depend on  $\sigma$, Fig. \ref{dE-Gauss.fig}(c).

For a beam centred at $\E_0=4$ GeV, another factor influences the averaged
spectrum.
Since the integration in Eq. (\ref{Results:eq.01}) is carried out from
$\E=1$ to 5 GeV, the contribution of interval $\Delta_1$ increases, leading
to an additional decrease in the averaged spectral distributions.
This feature is reflected in  Figs. \ref{dE-Gauss.fig}(b) and (d).

%%%%%%%%%%%%%%%%%%%%%%%%%%%%%%%%%%%%%%%%%%%%%%%%%%%%%%%%%%%%%%%%%
% \pagebreak
\subsection{Spectra for experimentally characterised beams
\label{ELI-beams}}

\begin{figure} [h]
\centering
\includegraphics[clip,width=0.491\textwidth]{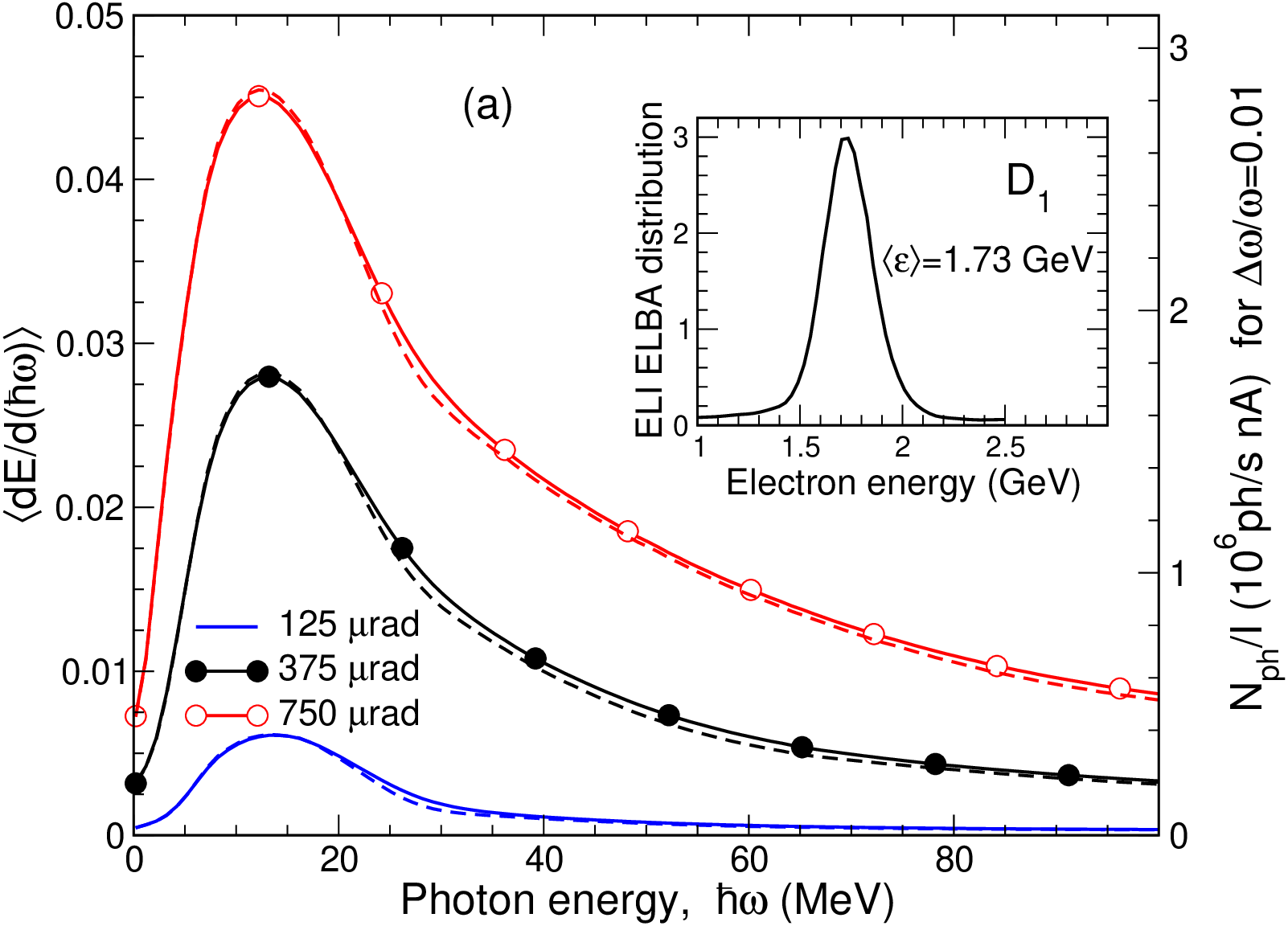}%{e-ELI-D1-dE_v06.eps}
\hspace*{0.05cm}
\includegraphics[clip,width=0.491\textwidth]{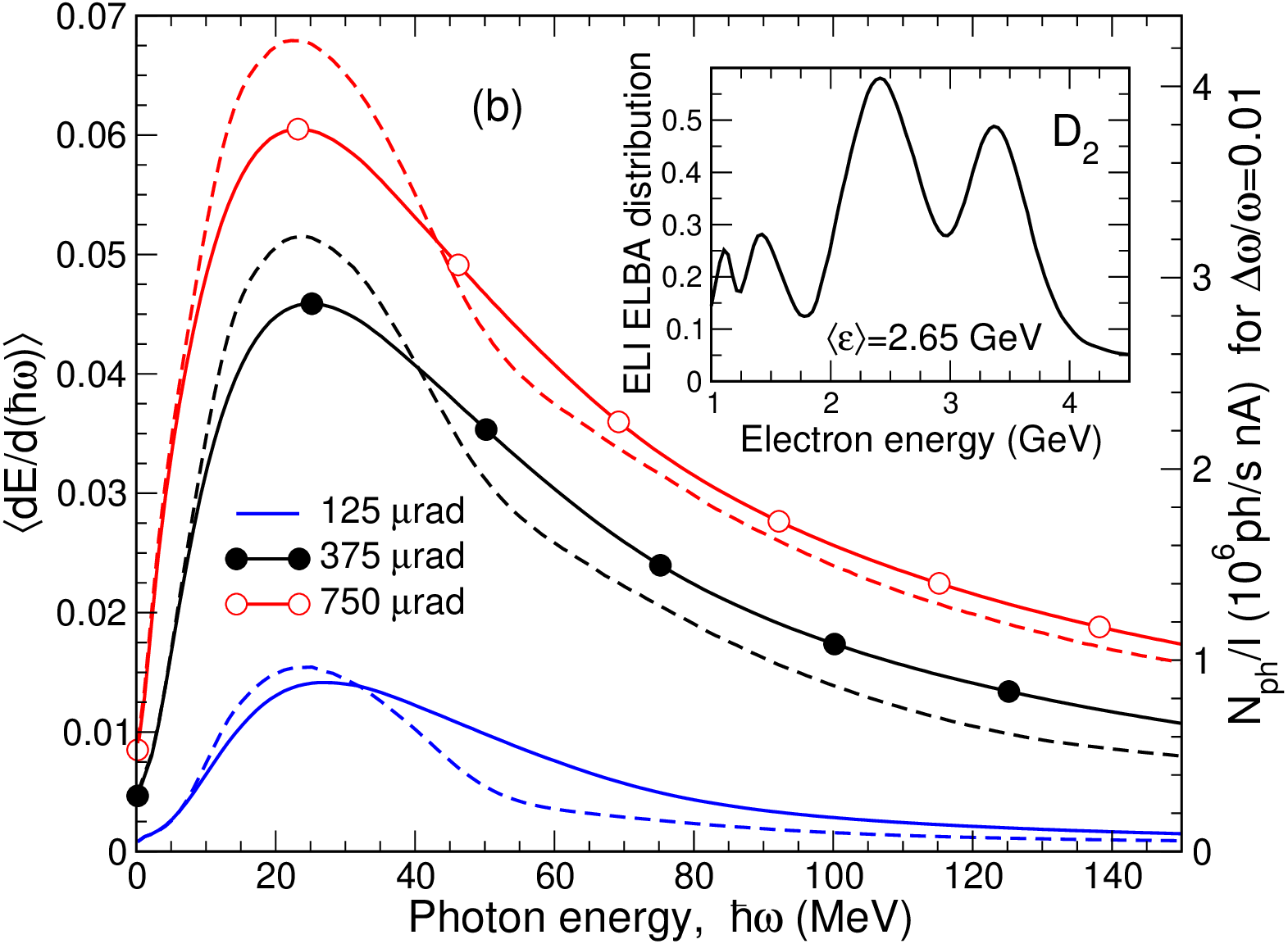}%{e-ELI-D2-dE_v06.eps}
\\
\vspace*{0.5cm}
\includegraphics[clip,width=0.491\textwidth]{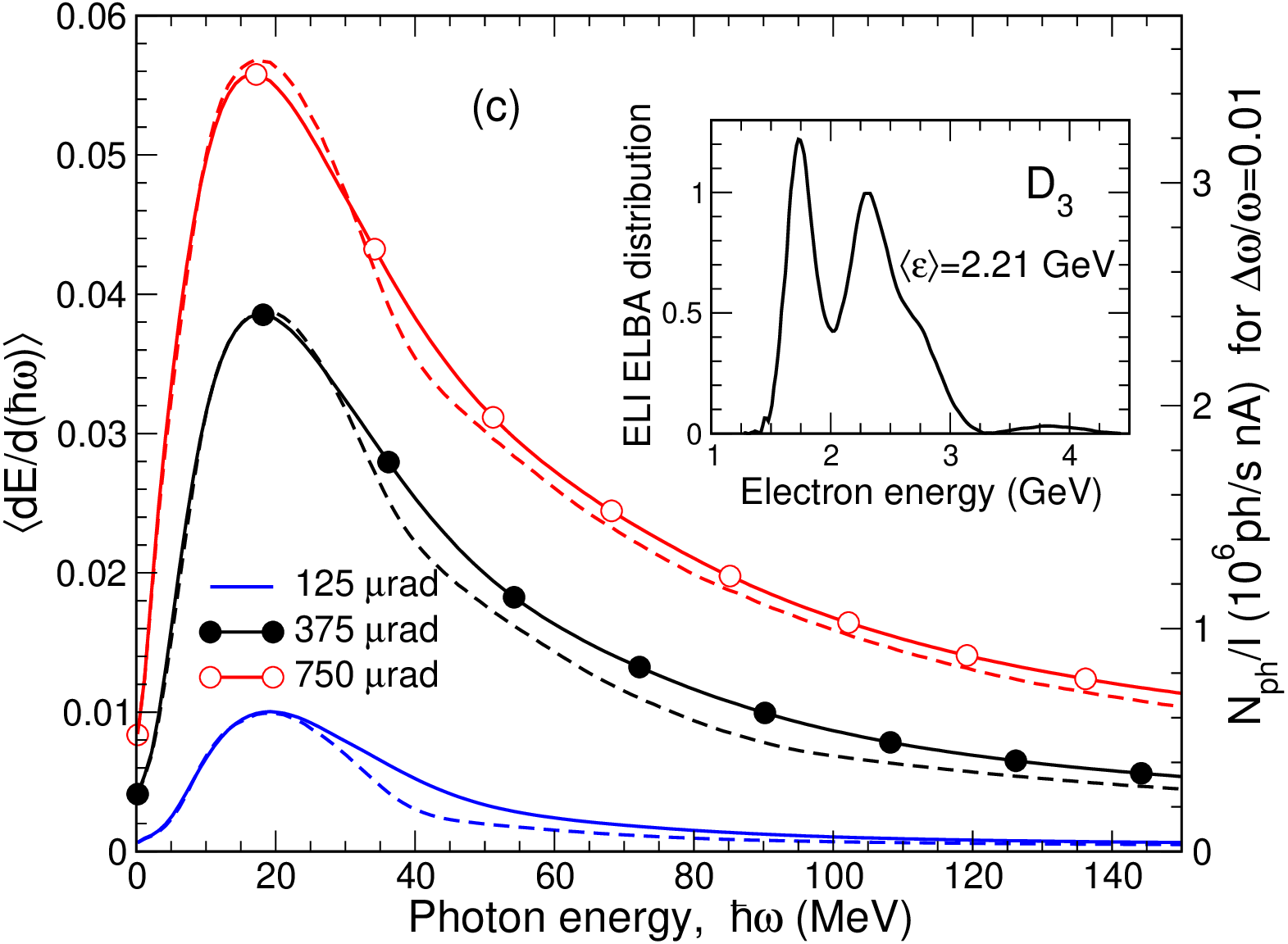}%{e-ELI-D3-dE_v03.eps}
\hspace*{0.05cm}
\includegraphics[clip,width=0.491\textwidth]{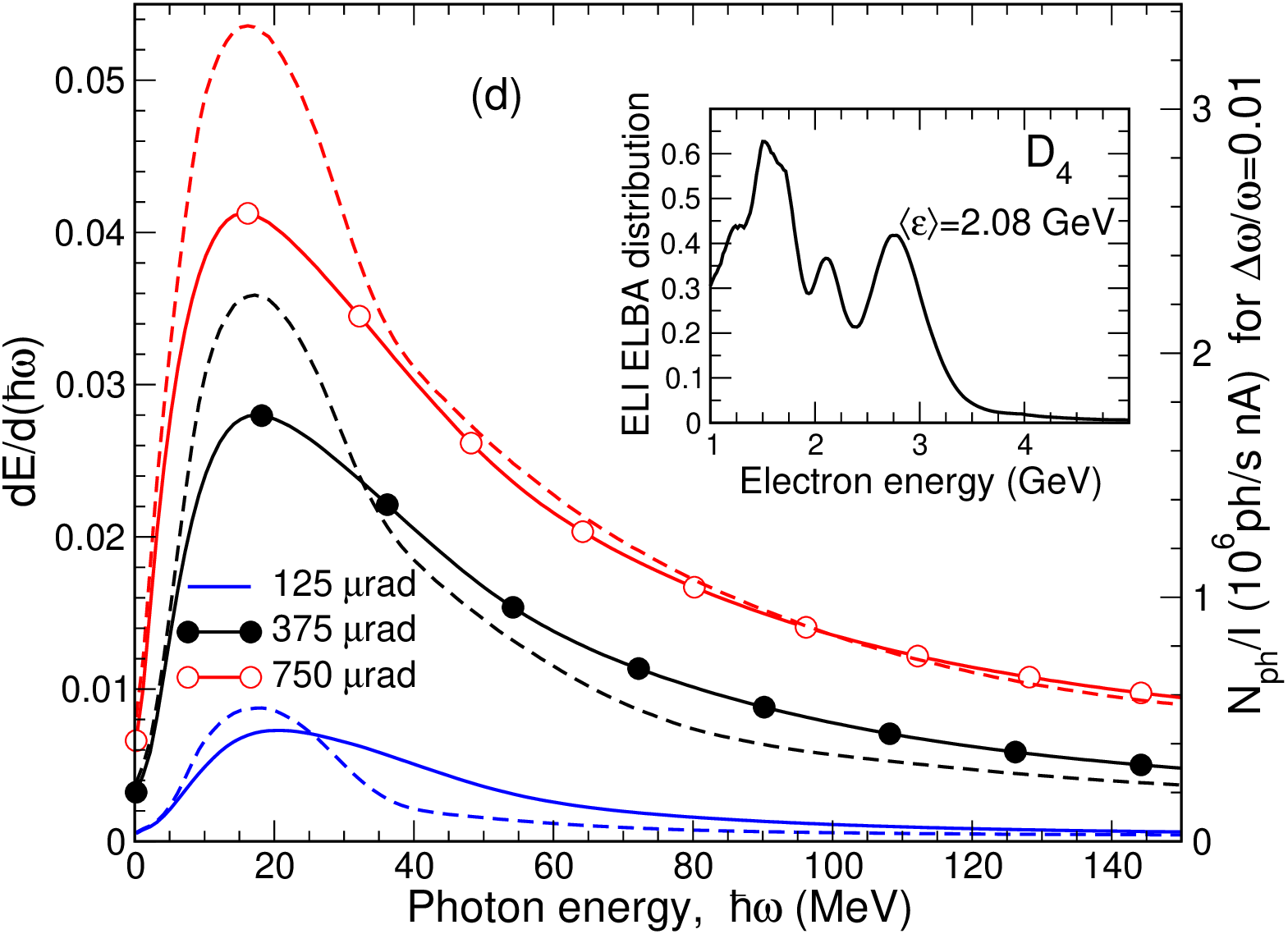}%{e-ELI-D4-dE_v03.eps}
\caption{
The spectral distributions of radiation emitted by the ELI ELBA electron beams
(left axes)
and the corresponding numbers of photons per second and per 1 nA
(right axes) are shown by the solid lines.
In each graph, the insets shows the corresponding energy distribution
$D_i$ ($i=1,\dots, 4$) of the beam particles as
characterised experimentally \cite{ELI-Ref14}
(see Fig. \ref{BeamDistributions.fig}).
In each graph, the three curves correspond to the
the emission within the cones with half-angles of $\theta_0 = 125$,
375 and 750 $\mu$rad as indicated in the legends.
The dashed curves in each graph show the dependencies calculated for the
energy $\langle \E\rangle$, indicated in the inset, which is equal
to the average energy of the beam particles.
The number of photons is calculated for the bandwidth
$\Delta \om /\om = 0.01$.
}
\label{ELI-beams.fig}
\end{figure}

The spectral distributions of radiation and the number of photons
emitted by the beams with experimentally characterised beams are shown as
solid lines in Figs. \ref{ELI-beams.fig}(a)-(d).
The dependencies shown correspond to the emission cones with half-angles
equal to 125, 375 and 750 $\mu$rad, as indicated in the legends.
In each graph, the inset shows the energy distribution of the beam particles.
The values of  $\langle \E \rangle$, indicated in the insets, represent the
average energy of the beam particles, calculated using the energy distributions.
For the sake of comparison, the dashed lines in each graph show the
dependencies calculated for a monoenergetic beam with an energy
$\langle \E \rangle$.

%%%%%% ELI beams: distributions + spectra
% %%%%%%%%%%%%%%%%%%%%%%%%%%%%%%%%%%%%

Figure \ref{ELI-beams.fig}(a) corresponds to a beam peaked at
$\langle \E \rangle = 1.73$ GeV and with a full width of approximately
0.5 GeV at the half-maximum.
The distribution is rather narrow and nearly symmetric with respect to
$\langle \E \rangle$.
It is seen that the averaged spectral distributions virtually do not
differ from those calculated for the monoenergetic beam with an energy
$\langle \E \rangle$, shown as dashed lines.

Figures \ref{ELI-beams.fig}(b)-(d) refer to the beams with
broader distributions that have several distinct, well-separated
maxima.
By comparing the solid and dashed curves, we can conclude that even in
the case of rather broad distributions (graphs (b) and (d)), the energy
spread of the beam particles does not smear out the main feature of
the channeling radiation, which manifests as a powerful maximum in the
spectral distribution.

%%%%%%%%%%%%%%%%%%%%%%%%%%%%%%%%%%%%%%%%%%%%%%%%%%%%%%%%%%%%%%%%%
\section{Conclusions  \label{Conclusions}}

The main result of the analysis presented in the paper is that the energy
spread of the particles in the LWFA beams does not  significantly affect
the intensity and profile of the channeling radiation (ChR) emitted
by the electrons.
The spectral distributions of radiation from the beams with an energy
spread of 10-20 per cent are very close to those from a monoenergetic
beam.
If the spread is much larger, then the peak intensity of ChR decreases, but
is still high in the absolute values.

These conclusions were drawn from numerical simulations of electrons
passing through a $L=600$ $\mu$m thick oriented  Si(110) crystal and
characterisation of the emitted radiation.
The simulations were performed for monoenergetic electron beams with
energies ranging from 1 to 5 GeV.
For each energy, the angular divergence of the beam was characterised by
a Gaussian distribution with a variance of 50 $\mu$rad.
The spectral distributions of radiation were calculated within the
photon energy range of $0.1 - 200$ MeV and for several values of the
half-angle of the emission cone $\theta_0$.
The data obtained for the monoenergetic beams were then used to
characterise the radiation emitted by beams with a finite energy spread.
This analysis was performed for model beams with Gaussian energy distribution
profiles and for several realistic LWFA beams characterised at the
ELI-ELBA facility.

We demonstrate that for the LWFA beams of an average current of 1 nA
a photon flux of several units of $10^5$ ph/s up to several units
of $10^6$ ph/s within the 1 per cent bandwidth and
in the photon energy range of several tens of MeV
can be achieved varying the half-angle of the emission cone from
$\theta_0=125$ to $\theta_0=750$ $\mu$rad.

%%%%%%%%%%%%%%%%%%%%%%%%%%%%
\section*{Acknowledgements}

The work was supported by the European Commission through
the Horizon  Europe EIC-Pathfinder-Project TECHNO-CLS
(Project No. 101046458).
We acknowledge the Frankfurt Center for Scientific Computing (CSC) for
providing computer facilities.

\vspace*{0.3cm}
\noindent
\textbf{Competing Interests.}
The authors do not declare any conflicts of interest, and there is no
financial interest to report.

\vspace*{0.3cm}
\noindent
\textbf{Authors Contributions.}
% %%%%%%%
% % \noindent
\textbf{IZ}:
Conceptualization; Methodology; Analysis; Simulation (beam properties);
Writing -- review \& editing.
\textbf{MN}: Methodology; Analysis.
\textbf{LVNG}: Simulation (beam properties); Analysis.
\textbf{J\v{S}}: Methodology (experimental work).
\textbf{FV}: Methodology (experimental work).
\textbf{AVK}: Conceptualization; Methodology; Simulations and analysis; Writing -- review \& editing.
\textbf{AVS}: Project administration; Conceptualization;
 Methodology; Analysis; Writing -- review \& editing.

 All authors reviewed the final manuscript.

%%%%%%%%%%%%%%%%%%%%%%%%%%%%%%%%%%%%%%
\section*{References}
%%%%%%%%%%%%%%%%%%%%%%%%%%%%%%%%%%%%%%


\begin{thebibliography}{99}

%%%%%%%
\bibitem{ELI-Ref01}
         T. Tajima and J. M. Dawson,
         Laser Electron Accelerator.
         \textit{Phys. Rev. Lett.}  \textbf{43}, 267-270 (1979)
        ({\url{https://doi.org/10.1103/PhysRevLett.43.267}}).

%%%%%%%
\bibitem{ELI-Ref02}
         E. Esarey, C. B. Schroeder, and W. P. Leemans,
         Physics of laser-driven plasma-based electron accelerators.
         \textit{Rev. Mod. Phys.}  \textbf{81}, 1229-1285 (2009)
        ({\url{https://doi.org/10.1103/RevModPhys.81.1229}}).

%%%%%%%
\bibitem{ELI-Ref03}
         S. V. Bulanov, T. Zh. Esirkepov, Y. Hayashi, H. Kiriyama,
         J. K. Koga, H. Kotaki, M. Mori, and M. Kando,
         On some theoretical problems of laser wake-field accelerators.
         \textit{J. Plasma Phys.} \textbf{82},  905820308 (2016)
        ({\url{https://doi.org/10.1017/S0022377816000623}}).

% %%%%%%%
% \bibitem{ELI-Ref04}
%          S. Bulanov, N. Naumova, F. Pegoraro, and J. Sakai,
%          Particle injection into the wave acceleration phase due to
%          nonlinear wake wave breaking,
%          \textit{Phys. Rev. E} \textbf{58}, R5257(R)  (1998)
%         ({\url{https://doi.org/10.1103/PhysRevE.58.R5257}}).

%%%%%%%
\bibitem{ELI-Ref14}
          J. \v{S}i\v{s}ma, M. Nevrkla, F. Vitha, S. Lorenz,
          I. Zymak, A. \v{S}p\'{a}dov\'{a}, A. Koll\'{a}rov\'{a},
          M. Jech, A. Jan\u{c}\'{a}rek, D. Peceli, C. M. Lazzarini,
          L. V. N. Goncalves, G. M. Grittani, S. V. Bulanov,
          J. E. Shrock, E. Rockafellow, A. J. Sloss, B. Miao,
          S. W. Hancock, and H. M. Milchberg,
         High-repetition-rate, all-reflective optical guiding and
         electron acceleration in helium using an off-axis axicon,
         \textit{High Power Laser Scie.  Engineering}
         \textbf{14}, e52 (2026)
       ({\url{https://doi.org/10.1017/hpl.2026.10154 }}).

%%%%%%%
\bibitem{ELI-Ref05}
         {\url{https://www.eli-beams.eu/}}

%%%%%%%
\bibitem{ELI-Ref10}
        C. M. Lazzarini, L. V. Goncalves, G. M. Grittani, S. Lorenz,
        M. Nevrkla, P. Valenta, T. Levato, S. V. Bulanov, and G. Korn,
        Electron acceleration at ELI-Beamlines: Towards high-energy and
        high-repetition rate accelerators,
        \textit{Int. J. Modern  Phys. A} \textit{34}, 1943010 (2019)
        ({\url{https://doi.org10.1142/S0217751X19430103}}).

%%%%%%%%
\bibitem{KorolSolovyov:EPJD_CLS_2020}
         A. V. Korol and A. V. Solov'yov,
         Crystal-based intense gamma-ray light sources,
         \textit{Europ. Phys. J. D} \textbf{74}, 201 (2020)
         ({\url{https://doi.org/10.1140/epjd/e2020-10239-8}}).

%%%%%%%%%
\bibitem{CLS-book_2022}%
         A.V. Korol and A.V. Solov'yov,
         \textit{Novel Light Sources beyond Free Electron Lasers}
         (Springer Nature Switzerland AG, 2022).
%%%%%%%%
\bibitem{KorolSushkoSolovyov:PRAB_v27_p100703_2024}%
         G.B. Sushko, A.V. Korol, and A.V. Solov’yov,
         Intense $\gamma$-ray light sources based on oriented
         single crystals,
         \textit{Phys. Rec. Accel. Beams} \textbf{27}, 100703 (2024)
        ({\url{https://doi.org/10.1103/PhysRevAccelBeams.27.100703}}).

%%%%%%%%%
\bibitem{NextGenerationGammaRayLS2022}
         C.R. Howell, M. W. Ahmed, A. Afanasev, D. Alesini,
         J.R.M. Annand,
         A. Aprahamian, D. L. Balabanski, S. V. Benson, A. Bernstein,
         C. R. Brune, J. Byrd, B. E. Carlsten, A. E. Champagne,
         S. Chattopadhyay, D. Davis, E. J. Downie, J. M. Durham,
         G. Feldman, H. Gao, C. G. R. Geddes, H. W. Grie\ss{}hammer,
         R. Hajima, H. Hao, D. Hornidge, J. Isaak, R.V.F. Janssens,
         D. P. Kendellen, M. A. Kovash, P.P. Marte, U.-G. Mei\ss{}ner,
         R. Miskimen, B. Pasquini, D. R. Phillips, N. Pietralla,
         D. Savran, M. R. Schindler, H. Sikora, W. M. Snow,
         R. P. Springer, C. Sun, C. Tang, B. Tiburzi, A. P. Tonchev,
         W. Tornow, C. A. Ur, D. Wang, H. R. Weller,
         V. Werner, Y. K. Wu, J. Yan, Z. Zhao, A. Zilges, and F. Zomer,
         International workshop on next generation gamma-ray source,
         \textit{J. Phys. G} \textbf{49}, 010502 (2022)
         ({\url{https://doi.org/10.1088/1361-6471/ac2827}}).


%%%%%%%%
\bibitem{TECHNO-CLS}%
       {\url{http://www.mbnresearch.com/TECHNO-CLS/Main}}

%%%%%%%%%
\bibitem{Lindhard}
      J. Lindhard,
      Influence of crystal lattice on motion of energetic
      charged particles,
       \textit{K. Dan. Vidensk. Selsk. Mat. Fys. Medd.} \textbf{34},
       1 (1965).
     ({\url{https://gymarkiv.sdu.dk/MFM/kdvs/mfm\%2030-39/mfm-34-14.pdf}}).

% %%%%%%%%
\bibitem{ChRad:Kumakhov1976}
         M. A. Kumakhov,
         On the theory of electromagnetic radiation of charged
         particles in a crystal,
         \textit{Phys. Lett.} \textbf{57A}, 17 (1976)
         ({\url{https://doi.org/10.1016/0375-9601(76)90438-2}}).

%%%%%%%
\bibitem{Mazzolari-EtAl:PRL_112_135503_2014}
         A. Mazzolari,  E. Bagli, L. Bandiera, V. Guidi,
         H. Backe, W. Lauth, V. Tikhomirov, A. Berra,
         D. Lietti, M. Prest, E. Vallazza, and D. De Salvador,
         Steering of a Sub-GeV Electron Beam through Planar Channeling
             Enhanced by Rechanneling,
         \textit{Phys. Rev. Lett.} \textbf{112}, 135503 (2014)
         ({\url{https://doi.org/10.1103/PhysRevLett.112.135503}}).

%%%%%%%
\bibitem{Shen-EtAl:NIMB_v424_p26_2018}
         H. Shen, Q. Zhao, F.S. Zhang, G. B. Sushko, A. V. Korol,
         and A. V. Solov'yov,
         Channeling and radiation of 855 MeV electrons and
         positrons in straight and bent tungsten (110) crystals,
         \textit{Nucl. Instrum. Methods B} \textbf{424}, 26 (2018)
         ({\url{https://doi.org/10.1016/j.nimb.2018.03.025}}).

%%%%%%%%%
\bibitem{BandieraEtAl_PRL_v115_025504_2015}
        L. Bandiera, E. Bagli, G. Germogli, V. Guidi, A. Mazzolari,
        H. Backe, W. Lauth, A. Berra, D. Lietti, M. Prest, D. De Salvador,
        E. Vallazza, and V. Tikhomirov,
        Investigation of the Electromagnetic Radiation Emitted by
        Sub-GeV Electrons in a Bent Crystal,
         \textit{Phys. Rev. Lett.} \textbf {115}, 025504 (2015)
        ({\url{https://doi.org/10.1103/PhysRevLett.115.025504}}).

%%%%%%%%%
\bibitem{BandieraEtAl_EPJC_v81_284_2021}
        L. Bandiera, A. Sytov, D. De Salvador, A. Mazzolari, E. Bagli,
        R. Camattari, S. Carturan, C. Durighello, G. Germogli, V. Guidi,
        P. Klag, W. Lauth, G. Maggioni, V. Mascagna, M. Prest,
        M. Romagnoni, M. Soldani, V. V. Tikhomirov, and E. Vallazza,
        Investigation on radiation generated by sub-GeV electrons in
        ultrashort silicon and germanium bent crystals,
         \textit{Europ. Phys. J. C } \textbf {81}, 284 (2021)
        ({\url{https://doi.org/10.1140/epjc/s10052-021-09071-2}}).

%%%%%%%%%
\bibitem{NegrelloEtAl_EPJC_v86_923_2026}
       R. Negrello, M. Romagnoni, A. Sytov, N. Canale, D. De Salvador,
       P. Fedeli, V. Guidi, V. V. Haurylavets, P. Klag, W. Lauth,
       L. Malagutti, A. Mazzolari, G. Patern\`{o}, F. Sgarbossa,
       M. Soldani, V. V. Tikhomirov, D. Valzani, and L. Bandiera,
       Beam steering and radiation generation of electrons in bent
       crystals in the sub-GeV domain,
         \textit{Europ. Phys. J. C } \textbf {86}, 923 (2026)
        ({\url{https://doi.org/10.1140/epjc/s10052-026-16146-5}}).

 %%%%%%%%%
\bibitem{KSG_review2004}
        A. V. Korol, A. V. Solov'yov, and W. Greiner,
        Channeling of Positrons through Periodically Bent Crystals:
        On the Feasibility of Crystalline Undulator and Gamma-Laser,
        \textit{Int. J. Mod. Phys. E} \textbf{13}, 867 (2004)
        ({\url{https://doi.org/10.1142/S0218301304002557}}).

%%%%%%%
\bibitem{ChannelingBook2014}%
         A. V. Korol, A. V. Solov'yov, and Walter Greiner,
        \textit{Channeling and Radiation in Periodically Bent Crystals (2nd ed.),}
        (Springer Series on Atomic, Optical, and Plasma Physics, vol. 69.
        Springer-Verlag, Heidelberg, New York, Dordrecht, London, 2014)

%%%%%%%
\bibitem{Backe-EtAl:PhysRevRes_v8_023200_2026}%
        H. Backe, J. Baruchel, S. B\'{e}nichou, R. Dowek, D. Eon,
        P. Everaere, L. Kirste, P. Klag, W. Lauth, P. Stra\v{n}\'{a}k,
        and T. N. Tran Caliste,
        Observation of narrow-band $\gamma$ radiation from a
        boron-doped diamond superlattice with an 855 MeV
        electron beam,
        \textit{Phys. Rev. Research} \textbf{8}, 023200 (2026)
         ({\url{https://doi.org/10.1103/bp89-s2v1}}).

%%%%%%%
\bibitem{BandieraEtAl_arXiv2611.15542_2026}
         L. Bandiera, N. Canale, S. Carsi, M. Cavallina, F. Cescato,
         N. Charitonidis, D. De Salvador, M. Diaz Castro, E. Diociaiuti,
         P. Fedeli, L. G. Foggetta, A. Forlani, A. Gianoli, V. Guidi,
         L. Malagutti, F. Mancarella, S. Mangiacavalli, A. Mazzolari,
         R. Negrello, G. Paternò, M. Prest, J. Reyes Garrido,
         M. Romagnoni, A. Saputi, F. Sgarbossa, A. Sytov,
         V. V. Tikhomirov, E. Vallazza, D. Valzani,
         Experimental Evidence for MeV Undulator Radiation Generated
         by Ultrarelativistic Positrons in a Periodically Bent
         Crystal,
         arXiv:2611.15542v3 (2026)
         ({\url{https://doi.org/10.48550/arXiv.2611.15542}}).

%%%%%%%%%%%%%%
\bibitem{Sytov-LWFA}
           Alexei Sytov, Hyeon Myung Jeong, Leejin Bae,
           Iryna Chaikovska, Hyoeun Choi, Gianfranco Patern\`{o},
           Laura Bandiera, and Inhyuk Nam,
         Compact ultrafast intense LWFA-driven crystal-based source
         of $\gamma$-radiation, positrons and neutrons.
         arXiv:2609.40005v1 (2026)
        ({\url{https://arxiv.org/abs/2609.40005}}).

%%%%%%%
\bibitem{ZymakEtAl:arXiv2610.25336_2026}
         I. Zymak, M. Nevrkla, L. V. N. Goncalves,
         J. \v{S}i\v{s}ma, F. Vitha, N. J. Mason,
         M. M\'arquez-Mijares, G. Rojas-Lorenzo, J. Rubayo-Soneira,
         A. V. Korol, A. V. Solov'yov,
         Construction of crystal-based light sources with LWFA
         electron beams,
         arXiv:2610.25336 (2026)
       ({\url{https://arxiv.org/abs/2610.25336}}).

%%%%%%%
\bibitem{ELI-Ref15}
          A. \v{S}p\'{a}dov\'{a}, P. Valenta, S. Lorenz, M. Nevrkla,
          J. Nejdl, G. M. Grittani, S. V. Bulanov,
          Toward controlling electron beam charge with
          nanoparticle-assisted laser wakefield accelerators.
          \textit{Phys. Plasmas} \textbf{32}, 123104 (2025)
         ({\url{https://doi.org/10.1063/5.0295050}}).

%%%%%%%
\bibitem{ELI-Ref18}
        J. van Tilborg, S. Steinke, C. G. R. Geddes, N. H. Matlis,
        B.H. Shaw, A. J. Gonsalves, J. V. Huijts, K. Nakamura,
        J. Daniels, C. B. Schroeder, C. Benedetti, E. Esarey,
        S. S. Bulanov, N. A. Bobrova, P. V. Sasorov, and W. P. Leemans,
        Active Plasma Lensing for Relativistic Laser-Plasma-Accelerated
        Electron Beams.
        \textit{Phys. Rev. Lett} \textbf{115}, 184802 (2015)
         ({\url{https://doi.org/10.1103/PhysRevLett.115.184802}}).

%%%%%%%%
\bibitem{KorolSushkoSolovyov:EPJD_v75_p107_2021}%
         A. V. Korol, G. B. Sushko, A. V. Solov’yov,
         All-atom relativistic molecular dynamics simulations of
         channelling and radiation processes in oriented crystals.
         \textit{Europ. Phys. J. D} \textbf{75}, 107 (2021)
         ({\url{https://doi.org/10.1140/epjd/s10053-021-00111-w}}).

%%%%%%%%
\bibitem{ScandaleTaratin:PhysRep_v815_p1_2019}%
         W. Scandale and A.M. Taratin,
         Channeling and volume reflection of high-energy charged particles
         in short bent crystals.
         Crystal assisted collimation of the accelerator beam halo.
         \textit{Phys. Rep.} \textbf{815}, 1,  (2019)
         ({\url{https://doi.org/10.1016/j.physrep.2019.04.003}}).

%%%%%%%%%
\bibitem{Jankowiak-EPJA_v28_p149_2006}
         A. Jankowiak,
        The Mainz Microtron MAMI - Past and future,
        \textit{Eur. Phys. J. A} \textbf{28}, 149-160 (2006)
        ({\url{https://doi.org/10.1140/epja/i2006-09-016-3}}).

%%%%%%%%%%%
\bibitem{Yakimenko-EtAl:PR-AB_v22_101301_2019}
         V. Yakimenko, L. Alsberg, E. Bong, G. Bouchard, C. Clarke,
         C. Emma,
         S. Green, C. Hast, M. J. Hogan, J. Seabury, N. Lipkowitz, B. O'Shea,
         D. Storey, G. White, and G. Yo.,
         FACET-II facility for advanced accelerator experimental tests,
         \textit{Phys. Rev. Accel. Beams} \textbf{22}, 101301 (2019)
         ({\url{https://doi.org/10.1103/PhysRevAccelBeams.22.101301}}).

%%%%%%%%%%%
\bibitem{Diener-EtAl:PR-AB_v22_101301_2019}
         R. Diener, J. Dreyling-Eschweiler, H. Ehrlichmann, I.M. Gregor,
         U. K\"{o}tz, U. Kr\"{a}mer, N. Meyners, N. Potylitsina-Kube,
         A. Sch\"{u}tz, P. Sch\"{u}tze, and M. Stanitzki,
         The DESY II test beam facility,
         \textit{Nucl. Instrum. Methods A} \textbf{922}, 265 (2019)
         ({\url{https://doi.org/10.1016/j.nima.2018.11.133}}).


%%%%%%%%
\bibitem{MBNExplorer_2012}%
         I. A. Solov'yov, A. V. Yakubovich, P. V. Nikolaev, I. Volkovets,
         A. V. Solov'yov,
         {MesoBioNano Explorer -- A universal program for multiscale computer
         simulations of complex molecular structure and dynamics.}
         \textit{J. Comp. Phys.} \textbf{33}, 2412 (2012).
        ({\url{https://doi.org/10.1002/jcc.23086}}).

%%%%%%%%%
\bibitem {MBN_ChannelingPaper_2013}%
         G. B. Sushko, V. G. Bezchastnov, I. A. Solov'yov,
         A. V. Korol,  W. Greiner,  A. V. Solov'yov,
         {Simulation of ultra-relativistic electrons and positrons
          channelling in crystals with MBN Explorer}.
         \textit{J. Comp. Phys.} \textbf{252}, 404 (2013)
         ({\url{https://doi.org/10.1016/j.jcp.2013.06.028}}).

%%%%%%%%%
\bibitem{SushkoKorolSolovyov:NIMB_v569_165911_2025}%
         G. B. Sushko, A. V. Korol, A. V. Solov’yov,
         Atomistic modeling of the channelling process with and without
         account for ionising collisions: A comparative study.
         \textit{ Nucl. Instrum. Methods B} \textbf{569}, 165911 (2025)
         ({\url{https://doi.org/10.1016/j.nimb.2025.165911}}).

%%%%%%%%%
\bibitem{KorolSolovyov:EPJD_v80_25_2026}%
         A. V. Korol and A. V. Solov’yov,
         The impact of ionising collisions on channelling and radiation
         emission for high-energy electrons and positrons.
         \textit{Europ. Phys. J. D} \textbf{80}, 25 (2026)
         ({\url{https://doi.org/10.1140/epjd/s10053-026-01124-z}}).

 %%%%%%%%%
\bibitem{BakEtAl_NuclPhysB_v254_p491_1985}
        J. Bak, J. A. Ellison, B. Marsh, F. E. Meyer, O. Pedersen,
        J. B. B. Petersen, E. Uggerh{\o}j, K. {\O}stergaard,
        S. P. M{\o}ller, A. H. S{\o}rensen, and M. Suffert.
        Channeling radiation from 2-55 Gev/c electrons and
        positrons: (I) planar case,
        \textit{Nucl. Phys. B.} \textbf{254}, 491--527 (1985)
        ({\url{https://doi.org/10.1016/0550-3213(85)90230-5}}).

 %%%%%%%%%
\bibitem{ParticleDataGroup2026}
         F. Takahashi et al. (Particle Data Group),
         \textit{Int. J. Mod. Phys. A} \textbf {41}, 2630011 (2026)
        ({\url{https://doi.org/10.1142/S0217751X26300115}}).

\end{thebibliography}
\end{document}